\pdfoutput=1
\documentclass[a4paper,USenglish]{lipics-v2021}
\hideLIPIcs
\usepackage{booktabs,tikz}
\usetikzlibrary{arrows.meta,positioning,calc}
\definecolor{ink}{HTML}{15374C}
\definecolor{teal}{HTML}{00645D}
\definecolor{rust}{HTML}{913712}

\title{Stateless Affine Reachability over the Integers Is~PSPACE-Complete}
\titlerunning{Stateless Affine Reachability over the Integers}
\author{Rui Tang}{OpenAsk}{}{}{}
\author{Yichi Zhang}{Stern School of Business, New York University}{}{}{}
\author{Yan Xia}{University of Science and Technology of China}{}{}{}
\authorrunning{R. Tang, Y. Zhang, and Y. Xia}
\Copyright{Rui Tang, Yichi Zhang, and Yan Xia}

\AtBeginDocument{\hypersetup{pdfsubject={Stateless affine reachability and return to zero}}}

\newcommand{\Z}{\mathbb Z}
\newcommand{\Q}{\mathbb Q}
\newcommand{\ps}{\textsf{PSPACE}}
\newcommand{\pcp}{\textsf{PCP}}
\newcommand{\val}{\operatorname{val}}
\begin{document}
\nolinenumbers
\maketitle
\begin{abstract}
Stateless affine reachability is PSPACE-complete over the integers and also when every state must be nonnegative. This settles both one-dimensional problems left open by Fremont (2013), including the integer case highlighted by Jaax and Kiefer (2020). For each fixed integer $q\ge3$, a constant number of maps $x\mapsto qx+b$ with binary integer translations suffices for hardness.

Over the integers, even deciding whether a nonempty word sends zero back to zero is PSPACE-complete at these slopes. At slope two, signs and parity decide return in polynomial time. For every integer $q\ge2$ the shortest return can be unique and exponentially long.

We encode a computation as a discounted sum. One digit determines whether the computation stops or restarts. A bounded integer run must return to some state, though perhaps never to its start. Deciding whether all schedules agree on boundedness, from a given start or from every start, is PSPACE-complete on the line and $\Pi^0_1$-complete in every fixed dimension at least two.
\end{abstract}

\section{What can a single register do?}
A program stores one integer. At each step it may apply any map $x\mapsto ax+b$ from a finite nonempty set, with $a,b\in\Z$. There are no guards or control states. Given the maps and integers $u,v$, can a finite word send $u$ to $v$? All integers are in binary unless stated otherwise.

Fremont~\cite{fremont} left the complexity open in 2013 for both $\Z$ and $\mathbb N=\{0,1,\ldots\}$. In 2020 Jaax and Kiefer~\cite[Section~6]{jaax} highlighted the gap between NP-hardness and \ps\ membership over $\Z$. We close it with distinct endpoints and transfer the lower bound to $\mathbb N$ in Corollary~\ref{cor:natural}.

\begin{theorem}[Reachability and return]\label{thm:stop}
Stateless affine reachability over $\Z$ is \ps-complete. There is an absolute constant $K$ such that for each fixed integer $q\ge3$ both problems below are \ps-complete for at most $K$ maps $x\mapsto qx+b$. One translation $b_-$ is negative and the rest are positive, with $t=-b_-/(q-1)$ integral.
\begin{enumerate}[(i)]
\item Can a finite word send $0$ to $t$?
\item Can a \emph{nonempty} word send $0$ back to $0$?
\end{enumerate}
On yes-instances of each reduction the first hit has a unique word $w$, possibly of exponential length. In (i) the hitting words are $w f_-^j$ for $j\ge0$, where $f_-(x)=qx+b_-$. In (ii) the return words are $w^j$ for $j\ge1$.
\end{theorem}

Every polynomial-space decision problem thus reduces in polynomial time to asking whether one register can return to zero in at least one step, freely reusing at most $K$ maps $x\mapsto3x+b$. A polynomial-time algorithm for this case would imply $\mathsf{P}=\mathsf{NP}=\mathsf{PSPACE}$.

The answers to (i) and (ii) can differ. With $3x+1$ and $3x-2$ we reach $t=1$, but every nonempty run from zero ends at $1$ modulo $3$. With $3x+2$ and $3x-6$ we have $0\to2\to0$, but only $3$ can precede $t=3$.

\subsection{Why slope two is different}
\begin{proposition}[A two-map witness]\label{binary}
For $x\mapsto 2x+b$ with translations in a finite nonempty set $E\subseteq\Z$, a nonempty return from zero exists if $0\in E$. Otherwise divide all translations by the largest common power of two. Return is possible exactly when the normalized set contains both signs and both parities. Two maps then suffice. The test takes polynomial time.
\end{proposition}
\begin{proof}
Dividing the translations divides every state reached from zero by the same factor. A return needs both signs. Its last translation must be even, and normalization leaves an odd translation.

Conversely, choose normalized translations $a>0$ and $-b<0$ of opposite parity. Such a pair exists since otherwise every positive and every negative would have the same parity. On the integers in $[-a,b)$ choose $2x+a$ if $2x<b-a$ and $2x-b$ otherwise. The selected image lies in the interval and equals $2x+a$ modulo $a+b$. The interval is a complete residue system and $a+b$ is odd, so this rule permutes it. In particular zero returns. The test needs only signs and counts of trailing zero bits.
\end{proof}

Neidmann~\cite[Theorem~6(ii)--(iii)]{neidmann} classifies the cyclic vertices and periods for the two maps $2y$ and $2y-(a+b)$. Setting $y=x+a$ recovers the pair above. The sign and parity test reduces the general case without zero to such pairs.

\emph{An easy decision with a long witness.} Take $E=\{1,1-3^k\}$ for $k\ge1$. After $n>0$ steps the endpoints from zero are $2^n-1-3^k j$ for $0\le j<2^n$, each from a unique word by binary expansion. Thus return is equivalent to $3^k\mid 2^n-1$. The least such $n$ is $2\cdot3^{k-1}$. Indeed $n$ must be even, and $4^m-1$ has exactly one factor of three when $3\nmid m$ by expansion of $(1+3)^m$. Each cubing adds one factor since $z^2+z+1\equiv3\bmod 9$ for $z\equiv1\bmod 3$. Thus the first return is unique and exponential in the bit length.

To test return to $u$, replace $x$ by $x-u$ and each translation $b$ by $b+u$. This leaves reachability between distinct points at slope two unresolved.

\subsection{How can arithmetic enforce a computation?}
Every map is always available. What stops a word from skipping a step of the computation and reaching the target anyway? We encode each step by a row of tiles. Each tile checks a horizontal color and a queued symbol. A mismatch leaves a signed error that no choice of later digits can cancel. A marker lets an accepting computation stop at the target or start again (Section~\ref{sec:radix}).

Jaax and Kiefer~\cite{jaax} proved \ps-hardness with control states. Niskanen~\cite{niskanen} used polynomial updates without control states. For stateless affine maps, Ko, Niskanen and Potapov~\cite[Section~5]{knp} proved NP-hardness from zero with nonnegative translations. Their common slope and number of maps depend on the input. We fix the slope and bound the number of maps, allowing one negative translation.

Cadilhac, Chistikov and Zetzsche~\cite[Theorem~3.2]{ccz} proved \ps-completeness of rational subset membership in the Baumslag--Solitar group $\mathrm{BS}(1,q)$. An automaton constrains the products and the target is a group element. Here any order is allowed. A product of length $k>0$ sends $x$ to $q^kx+r$, so return asks whether the semigroup meets $\{x\mapsto q^kx:k\ge1\}$. Chen et al.~\cite{bounded} prove \ps-completeness with one state, addition and an explicit interval constraint. In our integer system, leaving a large interval is legal but prevents a later hit.

Section~\ref{sec:agreement} asks what changes if the run can choose its point of return. We settle agreement on the line before turning to the undecidable planar case.

\section{Forcing a computation without control states}\label{sec:radix}
To force a finite hit, we first force an entire infinite run. Let $E$ be a finite nonempty set of integer translations. For $q\ge2$ write $S_q(E)=\{\sum_{i\ge1}b_i q^{-i}:b_i\in E\}$. A run $x_i=qx_{i-1}+b_i$ from zero is bounded exactly when its sum vanishes. Indeed $q^{-n}x_n$ is the partial sum. If the full sum vanishes, $x_n$ is the negative of the remaining tail with indices reset, so $|x_n|\le\max_{b\in E}|b|/(q-1)$.

We encode a machine so that a bounded run checks a computation one tile at a time. Once the machine accepts, one special digit can force the run to stay at $t$ or to return to zero and repeat. We say that schedules \emph{agree} at a point if all infinite words give bounded runs from it or all give unbounded runs.

\begin{theorem}\label{thm:fixed}
There is an absolute constant $K$ such that for each fixed integer $q\ge3$
both problems below are \ps-complete with at most $K$ binary-encoded
integer weights. Exactly one weight is negative and the rest are positive.
\begin{enumerate}[(i)]
\item deciding $0\in S_q(E)$, with no restriction on the order of weights;
\item deciding agreement at zero for the maps $x\mapsto qx+b$, $b\in E$.
\end{enumerate}
With strictly positive weights, membership of a specified integer target
is also \ps-complete under the same cardinality bound.
\end{theorem}

The proof of Theorem~\ref{thm:fixed} has two steps. Lemma~\ref{lem:fixedstrip} encodes the computation with a fixed set of tiles. Lemma~\ref{lem:clock} forces a fixed number of zeros between successive tiles, even though the digits may be chosen in any order. Theorem~\ref{thm:stop} will use that gap to exclude a premature stop or restart.

Consider a strip of width $L$ with prescribed initial colors. Its boundary is a horizontal color $a$ and a queue
$z=(z_0,\ldots,z_{L-1})$ of vertical colors. A tile $T=(l,r,u,v)$
is legal when $l=a$ and $u=z_0$. The next boundary is
$(r,z')$ with $z'=(z_1,\ldots,z_{L-1},v)$. The queue update also
defines a candidate next boundary for an illegal tile.

\begin{lemma}\label{lem:fixedstrip}
For one fixed tile set it is \ps-hard to decide whether a given initial boundary admits an infinite legal stream. On the instances of the reduction such a stream is unique when it exists. It eventually repeats a row with a distinguished mark immediately before the right sentinel. At least $2^{L-2}$ complete rows precede the first occurrence of this mark.
\end{lemma}
\begin{proof}
Fix a deterministic one-tape polynomial-space decider for intersection nonemptiness of a list of DFAs~\cite{kozen,dfa}. For input $w$ choose $n=p(|w|)\ge\max(2,|w|)$ for a fixed polynomial $p$ bounding the space of the entire computation. Take $L=n+2$. The initial boundary has horizontal color $*$ and queue
\[
             (\mathsf L,u_1,\ldots,u_n,\mathsf R).
\]
The two sentinels never change. Each cell $u_i$ records a work symbol, a counter bit, a read-only marker (first, interior or last), and either a control state or no head. Initially the work track contains $w$ padded with blanks, the bits are zero and only cell~1 has a head. Each move reads the scanned cell and its marker. The head stays in cells $1$ through $n$. The reduction writes this queue in polynomial time.

\paragraph*{A delay with three control states}
Use the leftmost bit as the least significant bit. Start in the carry state $\mathsf{inc}$ at cell~1. The states $\mathsf{back}$ and $\mathsf{done}$ return to the first cell after an ordinary increment and after overflow, respectively. These states preserve the work track.

\begin{center}
\begin{tabular}{@{}lll@{}}
\toprule
State and bit & Position & Update, move and next state\\
\midrule
$\mathsf{inc},1$ & before the last cell & write $0$, right, $\mathsf{inc}$\\
$\mathsf{inc},1$ & last cell & write $0$, left, $\mathsf{done}$\\
$\mathsf{inc},0$ & after the first cell & write $1$, left, $\mathsf{back}$\\
$\mathsf{inc},0$ & first cell & write $1$, stay, $\mathsf{inc}$\\
$\mathsf{back}$ or $\mathsf{done}$ & after the first cell & keep bit, left, same state\\
$\mathsf{back}$ & first cell & keep bit, stay, $\mathsf{inc}$\\
$\mathsf{done}$ & first cell & keep bit, stay, $q_{\rm init}$\\
\bottomrule
\end{tabular}
\end{center}

Starting from $\mathsf{inc}$ at the first cell, the head erases precisely the initial run of ones. If a zero follows, the head sets it to one and returns to $\mathsf{inc}$ at the first cell. This increments the represented value by one. Only an all-ones word reaches $\mathsf{done}$, which restores the head to cell~1 and starts the decider in state $q_{\rm init}$ with all bits zero. Thus the delay performs exactly $2^n$ increments including overflow, each taking at least one transition.

\paragraph*{Halting conventions}
The decider ignores the counter. Upon acceptance it moves right until it reaches the last cell, then enters a stationary state $q_{\rm acc}$ that leaves the cell unchanged. If already there, it enters $q_{\rm acc}$ without moving. This state at the last cell is the distinguished mark. Rejection has no successor.

\paragraph*{One row is one transition}
Let $f(x,y,z)$ be the next symbol at the center of a triple of adjacent cells, allowing the appropriate sentinel as an outer neighbor. With no head in the triple, copy $y$. With one head, evaluate its transition using its own symbol and marker. If the head is at the center, write its new tracks there and retain its new state only for a stay move. If a neighboring head moves into the center, attach its new state to the unchanged tracks of $y$. If a neighboring head stays or moves away, copy $y$. Leave $f$ undefined for inconsistent local data, multiple heads or an undefined transition, in particular at a rejecting head. These rules depend only on a fixed finite alphabet.

Using the tile convention $(l,r,u,v)$, take the following tiles for interior symbols $y$ and allowed neighbors $x,z$.
\[
\begin{aligned}
  &(*,(\mathsf L,y),\mathsf L,\mathsf L),\\
  &((x,y),(y,z),y,f(x,y,z)) &&\text{when $f(x,y,z)$ is defined},\\
  &((y,\mathsf R),*,\mathsf R,\mathsf R).
\end{aligned}
\]
There are no other tiles. The first tile guesses the first cell. Every interior tile checks the preceding guess against the queue front and guesses the next symbol. The right sentinel checks the final guess. A wrong guess thus blocks the very next tile. At $q_{\rm acc}$ the local rule copies every cell. From a valid nonrejecting configuration exactly one row completes, writing its successor and restoring $*$. At a rejecting configuration no row completes.

Induction on complete rows now gives the unique computation from the initial queue. Since the decider halts, only acceptance yields an infinite stream. Its stationary row repeats forever. All tile choices are fixed independently of $w$, $n$ and the radix.
\end{proof}

\paragraph*{Encoding the boundary}
Set $\rho=1/q$. Write each color with $\ell\ge1$ bits, padding with zeros.
Use $s=4\ell$ positions, starting at $h=s+4$, in a block of length $m=h+s$
numbered from zero. The first $2\ell$ positions encode a horizontal color
and the last $2\ell$ a vertical color. Encode a bit one at positions $j,j+1$
by $\rho^j-\rho^{j+1}$ and a bit zero by zero. Write $H,V$ for the two
sums. A difference between distinct colors has both a positive and a
negative coefficient in its own positions. For example, a differing
bit contributes $(1,-1)$ or $(-1,1)$. This redundancy prevents an
extra tile from repairing a failed test.

\emph{Why the signs matter.} Suppose two colors differ in one bit. If the discrepancy is $(1,-1)$, an extra digit in the first position could cancel the $1$. It cannot remove the $-1$ in the second position. The only remaining danger is a carry from lower positions. Lemma~\ref{lem:clock} rules this out, even in base three.
For a boundary and a tile define
\begin{align*}
 F(a,z)&=1+H(a)+\sum_{i=0}^{L-1}\rho^{im} V(z_i),\\
 A(T)&=1-\rho^m+H(l)+V(u)-\rho^m H(r)-\rho^{Lm}V(v).
\end{align*}
All color positions in $A$ are disjoint, even for $L=1$, when the
output colors share a block but use different halves. The term
$-\rho^m$ occupies a separate position. Each coefficient in $A-1$
or $F-1$ has magnitude at most one and index at least $h$. Hence
$|A-1|,|F-1|\le\rho^h/(1-\rho)\le2\rho^h$, and every tile digit
is positive. Distinct tiles have distinct digits. Indeed a difference
of two encodings has coefficients in $\{-1,0,1\}$. Scaling to integers
and reducing successively modulo $q$ recovers each coefficient,
hence the four colors.
Let $\Delta=H(a)-H(l)+V(z_0)-V(u)$. Direct cancellation gives
\begin{equation}\label{eq:clock}
 F(a,z)=A(T)+\rho^m F(r,z')+\Delta .
\end{equation}

\begin{lemma}[Spacing forced by equality]\label{lem:clock}
Let $W=\{0\}\cup\{A(T): T\text{ a tile}\}$.
A representation $F(a,z)=\sum_{j\ge0}d_j\rho^j$ over $W$ exists
exactly when the strip has an infinite legal stream. Every such
representation has one legal tile followed by $m-1$ zeros in each block.
\end{lemma}
\begin{proof}
Legal blocks telescope by~\eqref{eq:clock} and the bounded remainder
tends to zero. Conversely, $d_0$ cannot vanish: the tail is at most
$(1+2\rho^h)\rho/(1-\rho)<1-2\rho^h$. Write $d_0=A(T)$.
Since $F-d_0\le4\rho^h$, a nonzero digit at $1\le j<h-1$
would already contribute at least $(1-2\rho^h)q^2\rho^h>4\rho^h$.

Put $\epsilon_j=\mathbf1\{d_j\ne0\}$ and $Z=\sum_{i\ge0}d_{m+i}\rho^i$.
Thus $0\le Z<1.6$. Since $d_j=\epsilon_j=0$ for $1\le j<h-1$, \eqref{eq:clock} gives
\[
 \Delta-\sum_{j=1}^{m-1}\epsilon_j\rho^j
 =\sum_{j=h-1}^{m-1}(d_j-\epsilon_j)\rho^j+\rho^m(Z-F(r,z')).
\]
The right side has magnitude at most
$3\rho^{2h-1}+1.1\rho^m<\rho^{m-1}$, since $2h-1=m+3$.
The left side is an integer multiple of $\rho^{m-1}$ and hence vanishes.
Each coefficient there lies in $[-2,1]$. Multiplying by $q^{m-1}$
and reducing modulo $q$ repeatedly shows that every coefficient is
zero, since zero is the only multiple of $q$ in $[-2,1]$, even at $q=3$. An illegal tile would give a negative coefficient
of $\Delta$ that no $\epsilon_j$ could remove. Thus the tile is legal, every
interior digit vanishes and $Z=F(r,z')$. Iterate at the next block.
\end{proof}

\begin{proof}[Proof of Theorem~\ref{thm:fixed}]
Use the fixed tiles of Lemma~\ref{lem:fixedstrip}. Let $D=q^{(L+1)m}$
and $t=D F(a,z)/q$. The exponents above ensure that $t$ and $DW$ are
integral, with $O(L)$ bits for fixed $q$. The zero-based indexing in
Lemma~\ref{lem:clock} gives $t\in S_q(DW)$ exactly on acceptance.
Set $E=\{Dd-(q-1)t:d\in W\}$. Then $S_q(E)=S_q(DW)-t$.
Only the zero filler becomes negative: $2\rho^h(2q-1)<1$ implies
$1-2\rho^h>(1-1/q)(1+2\rho^h)$. The alphabet adds one filler to the fixed tiles. Adding $q-1$ to each weight in
$DW$ gives the positive version with target $t+1$. In this version the alphabet
depends only on the width, for fixed $q$ and the fixed machine. The
initial tape contents enter only through the target.

Repeating the map with negative translation from zero gives escape, so agreement at
zero is equivalent to nonmembership. Use closure under complement and
the upper bounds proved in Sections~\ref{line} and~\ref{sums}.
\end{proof}

\emph{How large is the alphabet?} For $N$ possible interior cell symbols, at most $N(N+1)^2$ interior tiles and $2N$ sentinel tiles suffice. The clearing step in Theorem~\ref{thm:stop} adds $N+2$ tiles. Including the filler and marker, we may take $K=N(N+1)^2+3N+4$. This bound depends on the fixed machine alone. It leaves open how few weights suffice.

\subsection{Uniqueness and the length of the period}

A short repeating tail need not reveal how to reach it. The deterministic
machine used above isolates these two parts of a representation.

\begin{theorem}[Uniqueness]\label{cor:unique}
Fix an integer $q\ge3$ and the bound $K$ of Theorem~\ref{thm:fixed}.
Both target problems there remain \ps-hard under the following promise.
The target has at most one infinite weight sequence, and any such sequence
is ultimately periodic with a period at most the input bit length.
Agreement at zero remains \ps-hard under the corresponding
promise on bounded schedules from zero.

Without a promise, deciding whether a specified target in either problem has \emph{exactly one} representation is \ps-complete.
\end{theorem}
\begin{proof}
Lemma~\ref{lem:fixedstrip} forces every complete row. Rejection blocks the stream and acceptance repeats one row forever. Lemma~\ref{lem:clock} pairs streams with representations, one block per tile. The shifts and scaling preserve this bijection. The repeated row gives period $mL$. Both the signed magnitude $(q-1)t$ and the positive target $t+1$ are at least $q^{(L+1)m-1}$, since $F(a,z)\ge1$. Each therefore has more than $mL$ bits. The partial sum identity pairs representations of zero with bounded schedules from zero. Complementing the source decision gives agreement hardness.

\paragraph*{Recognizing uniqueness}
The reduction already gives hardness, as every attainable target it produces has just one representation.
For the upper bound start at the integer target $y$ and follow edges
$z\mapsto qz-d$ for allowed digits $d$. With $M=\max_d |d|$,
every residual on a representation lies in
$[-M/(q-1),M/(q-1)]$, since it is the sum of the remaining tail with
the indices reset. Conversely any infinite walk in this interval
represents $y$, by telescoping. Treat digits as a set. Reject the empty set before computing $M$ and reject targets outside the interval. There are at most $2M+1$ vertices.

Two streams exist exactly when some reachable residual has two
distinct outgoing digits whose successors both admit infinite walks.
Indeed the first difference of the two streams supplies the fork.
A shortest path to it has at most $2M$ edges. Each continuation need only reach a cycle.
The counters and residuals for all three searches require polynomial
space as in Section~\ref{line}. Testing existence and excluding
such a fork gives the claimed upper bound.
\end{proof}

\emph{A small example.} At base three the target $1$ over $\{0,8\}$ has the unique representation
$(0,8)^\omega$. The only viable residuals from $1$ alternate between
$1$ and $3$. Over $\{0,6,9\}$ the first digit is again forced to be
zero, but at $3$ the digits $6$ and $9$ both have infinite continuations.
The two sequences $0\,6^\omega$ and $0\,9\,0^\omega$ already witness
the failure of uniqueness.

\subsection{Two finite questions from one infinite representation}\label{sec:terminal}
\begin{figure}[ht]
\centering
\begin{tikzpicture}[x=1cm,y=1cm,font=\small,>=Stealth,
  chunk/.style={minimum height=8mm,draw=ink!70,rounded corners=1.5pt,fill=ink!4,text=ink},
  tag/.style={font=\footnotesize\sffamily,text=ink}]
\node[chunk,minimum width=27mm] (first) at (1.4,0) {$A(T_1)\;0^{m-1}$};
\node[tag] at (1.4,.78) {First tile};
\node at (3.38,0) {$\cdots$};
\node[chunk,minimum width=27mm] (last) at (5.4,0) {$A(T_s)\;0^{m-1}$};
\node[tag] at (5.4,.78) {Last clearing tile};
\node[chunk,minimum width=12mm,draw=rust,fill=rust!7,text=rust] (stop) at (8,0) {$1$};
\node[tag,text=rust] at (8,.78) {Stop};
\node[chunk,minimum width=24mm,draw=teal,fill=teal!7,text=teal] (tail) at (10.9,0) {$0^\omega$};
\node[tag,text=teal] at (10.9,.78) {Filler forever};
\draw[->,thick,ink] (last.east) -- (stop.west);
\draw[->,thick,teal] (stop.east) -- (tail.west);
\draw[ink] (.05,-.55) -- (.05,-.72) -- (8.6,-.72) -- (8.6,-.55);
\node[tag] at (4.32,-1.05) {The finite prefix first reaches $t$};
\node[tag,text=teal] at (10.9,-1.05) {$f_-(t)=t$};
\end{tikzpicture}
\caption{The unique digit sequence on an accepting instance of Theorem~\ref{thm:stop}(i). The boxes show unscaled digits. After translation, each zero denotes the map $f_-$, including the zeros between tiles.}\label{fig:stop}
\end{figure}
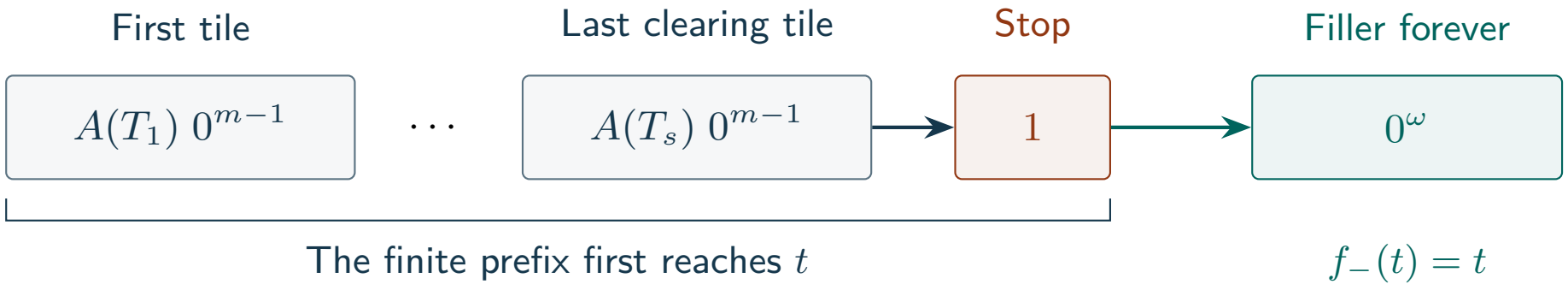

The last simulated transition enters a clearing phase. Besides the clearing tiles, we add a marker that can be read once the queue is empty of old symbols. We first prove that it cannot occur earlier.

\emph{Clearing.} Use the machine of Lemma~\ref{lem:fixedstrip}. Reserve code zero for a new horizontal color $c$ and a new vertical symbol $e$. Give all old colors, including $*$, nonzero codes.
For every right-sentinel tile whose checked neighbor $y$ carries $q_{\rm acc}$, replace its output color $*$ by $c$. Retain the input check $(y,\mathsf R)$ and the copy of $\mathsf R$. Add exactly the tiles $(c,c,u,e)$ for old vertical symbols $u$, including both sentinels.

\emph{Stop or restart.} Write $F_0=F(*,z^{(0)})$ for the initial value. Add a single digit to $W$,
\[
 P_\eta=1-\eta\rho^m F_0,\qquad
 \eta=0\ \text{in (i)},\quad \eta=1\ \text{in (ii)}.
\] At the cleared boundary $F(c,e^L)=1$. The digit $P_0$ leaves a zero tail (Figure~\ref{fig:stop}). The digit $P_1$ followed by $m-1$ zeros restores $F_0$ at the next block.

We have $|P_\eta-1|\le2\rho^m$. In $A(T)-P_\eta$ the first block contains $H(l)+V(u)\ne0$, since every tile reads an old symbol $u$. Overlapping codes in later blocks are subtracted bit by bit. The separate coefficient at position $m$ is $\eta-1$. All coefficients lie in $\{-1,0,1\}$, so successive reduction modulo $q$ rules out equality.

\begin{lemma}[The first marker]\label{lem:marker}
A representation of $F_0$ exists exactly on acceptance. It is unique when it exists. If the horizontal color first becomes $c$ after $r$ tiles, the first marker occurs at index $(r+L)m$, after exactly $L$ clearing tiles. For $\eta=0$ only zeros follow. For $\eta=1$ the marker and $m-1$ zeros restore $F_0$ at the next block boundary.
\end{lemma}
\begin{proof}
\emph{From the initial queue.}
Fix a representation of $F_0$. At the start of block $k$, if the first $km$ digits contain no marker, they encode $k$ legal tiles leading to $(a_k,z^{(k)})$ with
\[
 \sum_{i\ge0}d_{km+i}\rho^i = F(a_k,z^{(k)}).
\]
Moreover, until the first entry into $c$, all queue symbols are old. If entry occurs after exactly $r$ tiles with queue $(u_0,\ldots,u_{L-1})$, then at every subsequent block reached up to and including the first marker,
\[
 (a_{r+j},z^{(r+j)})=(c,(u_j,\ldots,u_{L-1},e^j)),\qquad 0\le j\le L,
\]
where $j$ counts clearing tiles and the old suffix is empty for $j=L$.

At $k=0$ we have the prescribed initial queue and the given representation. For the induction step, the marker satisfies the size bounds in Lemma~\ref{lem:clock}, so the leading digit cannot vanish. If it is a tile digit, the lemma's proof still forces a legal tile, $m-1$ zeros and the stated next residual, even if a later digit is a marker. Thus no marker lies inside a tile block. Ordinary tiles preserve the old alphabet, including on entry into $c$. Each clearing tile takes the first old symbol and appends $e$. This proves the induction. At $j=L$ no tile is legal.

A first marker must occur at some block boundary. Otherwise we would complete infinitely many checked rows or clear forever. The decider halts, rejection blocks a row, acceptance enters $c$, and clearing lasts at most $L$ tiles.

\emph{Why a premature marker fails.}
At this first occurrence put $(a,z)=(a_k,z^{(k)})$ and restart indices at $d_0=P_\eta$. Then
\[
 F(a,z)-P_\eta=\Delta+\rho^m(G+\eta F_0),\qquad
 \Delta=H(a)+V(z_0),\qquad G=\sum_{i=1}^{L-1}\rho^{(i-1)m}V(z_i).
\]
As in Lemma~\ref{lem:clock}, let $\epsilon_j=\mathbf1\{d_j\ne0\}$ and $Z=\sum_{i\ge0}d_{m+i}\rho^i$. The same bound on $F-d_0$ excludes nonzero digits at $1\le j<h-1$. Subtracting the two expressions for $F$ gives
\[
 \Delta-\sum_{j=1}^{m-1}\epsilon_j\rho^j
 =\sum_{j=h-1}^{m-1}(d_j-\epsilon_j)\rho^j+\rho^m(Z-G-\eta F_0).
\]
Since $0\le G\le2\rho^h$, $1\le F_0\le1+2\rho^h$ and $0\le Z<1.6$, we have $|Z-G-\eta F_0|\le1.6$. The right side has magnitude at most $3\rho^{2h-1}+1.6\rho^m<\rho^{m-1}$ even at $q=3$. The left side is a multiple of $\rho^{m-1}$, so it vanishes. Its coefficients lie in $[-2,1]$ and vanish separately by successive reduction modulo $q$. Each nonzero bit of either color would contribute a negative coefficient that subtracting $\epsilon_j$ cannot cancel. Thus $\Delta=0$ and all interior digits vanish. Hence $a=c$ and $z_0=e$. This alone leaves the rest of an arbitrary queue unconstrained. In the reachable queue, $j<L$ would give $z_0=u_j$, an old symbol. Thus $j=L$, the first marker occurs in block $r+L$, and $z=e^L$. Hence $G=0$ and $Z=\eta F_0$.

Rejection precludes entry into $c$. On acceptance the checked rows and $L$ clearing tiles are unique. In (i) all digits after the marker vanish by positivity. In (ii) the next block starts again at $F_0$, so the entire argument repeats. Conversely these streams represent $F_0$ by telescoping~\eqref{eq:clock} through the legal blocks and using $1=P_\eta+\rho^m\eta F_0$ at each marker. The bounded remainder tends to zero.
\end{proof}

\emph{One block too early.} Just before the last clearing tile the boundary is $(c,(\mathsf R,e^{L-1}))$. Here $F-P_1=V(\mathsf R)+\rho^m F_0$. The nonzero code of $\mathsf R$ still has a negative coefficient that no interior digit can cancel. One tile later only $\rho^m F_0$ remains, exactly the residual needed for a restart.

\begin{proof}[Proof of Theorem~\ref{thm:stop}]
Part (i) suffices for hardness of unrestricted reachability since $0\ne t$. The known upper bound~\cite[p.~48:3]{jaax} follows from Finkel, G\"oller and Haase~\cite[Section~2.2 and Theorem~7]{fgh}. Their one-register machine permits binary integers, updates in $\Z[x]$ and the invariant $0=0$. Give each map $f$ a private state $v_f$ and edges $s\xrightarrow{f}v_f\xrightarrow{\mathrm{id}}s$. Paths from $s$ to $s$ implement exactly the compositions, including constants and negative slopes. For nonempty words try each first map separately. This gives a polynomial reduction.

For the two fixed-slope cases a direct upper bound suffices. Put $M=\max_b|b|$. Outside $[-M,M]$ absolute value grows strictly. Both targets lie inside. A shortest nonempty hit takes at most $2M+1$ steps, since no vertex repeats before the final step. Guess a path in polynomial space, testing for a hit only after a step.

\emph{From infinite runs to finite words.} Apply Lemma~\ref{lem:marker} with $\eta=0$ for (i) and $\eta=1$ for (ii).
As in Theorem~\ref{thm:fixed} take $D=q^{(L+1)m}$, $t=DF_0/q$ and $b(d)=Dd-(q-1)t$. The largest exponent in $\rho^m F_0$ is at most $(L+1)m-1$, so $DP_\eta$ is integral. The sign estimate of Theorem~\ref{thm:fixed} still applies since $|P_\eta-1|\le2\rho^h$. Only the filler becomes negative. Representations correspond exactly to bounded runs from zero, with $x_k=t-(D/q)\sum_{i\ge0}d_{k+i}\rho^i$.

In (i) the prefix through $P_0$ reaches $t$ and the filler fixes it. Any hit extends by fillers. Uniqueness and the distinct final marker force the first hit to occur precisely there. This also gives the promise hardness of Theorem~\ref{cor:unique} with a constant tail of the least weight, even after the shift to positive weights.

In (ii) the first restart block restores $F_0$, hence $x_k=0$ at its end. Let $w$ be the word through this block, of length $(r+L+1)m$. The unique bounded schedule $w^\omega$ has one marker per copy of $w$. Repeating any nonempty return word produces this schedule. The marker positions force the return length to be a multiple of $|w|$, so the word is a positive power of $w$.

The only bounded schedule from zero on acceptance is therefore $w f_-^\omega$ in (i) and $w^\omega$ in (ii). In both cases at least $2^{L-2}$ full rows precede acceptance by Lemma~\ref{lem:fixedstrip}. The first hit takes at least $mL2^{L-2}$ steps, while the input has $O(L)$ bits for fixed $q$ and accepting inputs have unbounded length.
\end{proof}

\subsection{Nonnegative runs}\label{sec:nonnegative}
In Fremont's second model~\cite[Section~3]{fremont}, the endpoints lie in $\mathbb N$ and a step is legal exactly when its result is nonnegative. Coefficients may still be negative.

\begin{corollary}[Reachability over $\mathbb N$]\label{cor:natural}
Stateless affine reachability and nonempty return to a given starting point over $\mathbb N$ are \ps-complete. Both remain so for any fixed integer $q\ge3$ with at most $K$ maps $y\mapsto qy+c$, all $c<0$, where $K$ is as in Theorem~\ref{thm:stop}.
\end{corollary}
\begin{proof}
For membership use the register machine in the proof of Theorem~\ref{thm:stop} with $y\ge0$ at every state. This is the upward-closed case of~\cite[Section~2.2, Table~1 and the paragraph after the proof of Theorem~7]{fgh}. For return try each legal first step.

For hardness take either restricted problem in Theorem~\ref{thm:stop}. Put $M=\max_b|b|>0$. Both $0$ and $t=-b_-/(q-1)$ lie in $[-M,M]$. Outside it $|qx+b|\ge q|x|-M>|x|$, so no successful path can leave. Shift $y=x+M$. The new start is $M$, the targets are $M+t$ and $M$, respectively, and each map becomes
\[
 y\longmapsto qy+c,\qquad c=b-(q-1)M\le -(q-2)M<0.
\]
After any prefix the shifted value is the original value plus $M$. Every successful path therefore stays in $[0,2M]$ after the shift. Conversely, subtracting $M$ from a legal path recovers the integer path. The transformation takes polynomial time and preserves the set of successful words, including their lengths and uniqueness at first hit.
\end{proof}

For example, $0\to2\to0$ from the introduction becomes $6\to8\to6$ under $3y-10$ and $3y-18$. The starting point is part of the input. When all translations are negative no first step from zero is legal.

\clearpage
\subsection{Consequences for matrices, finite sums and logic}\label{sec:uses}

\begin{corollary}\label{cor:uses}
Fix an integer $q\ge3$. The following bounds hold with the absolute constant $K$ of Theorem~\ref{thm:stop} and binary encoding of all integer parameters. All input alphabets and generating sets are nonempty.
\begin{enumerate}[(i)]
\item Vector reachability from $(0,1)^{\mathsf T}$ to $(t,1)^{\mathsf T}$ is \ps-complete for at most $K$ upper triangular integer matrices with common diagonal $(q,1)$. Deciding whether a nonempty product is diagonal is also \ps-complete.
\item The finite-word target discounted-sum problem is \ps-complete with discount $1/q$, at most $K$ nonnegative integer weights and a positive integer target. Every order is allowed.
\item Subsumption with respect to general TBoxes in $\mathcal{EL}(\mathcal D_{\Q,\mathrm{aff}})$ is \ps-hard. Under unrestricted model semantics, at most $K+2$ inclusions, one role, one concrete feature and paths of length at most two suffice.
\end{enumerate}
\end{corollary}

\begin{proof}
\emph{(i)}
Use the embedding of Jaax and Kiefer~\cite[Proposition~1(2)]{jaax}. For each $b$ take
\[
 M_b=\begin{pmatrix}q&b\\0&1\end{pmatrix},
 \qquad M_b\binom{x}{1}=\binom{qx+b}{1}.
\]
A nonempty product is diagonal exactly when it returns $(0,1)^{\mathsf T}$ to itself. Theorem~\ref{thm:stop} gives both lower bounds. For both upper bounds search $|x|\le\max(|t|,\max_b|b|)$, taking $t=0$ for return. Outside, absolute value increases strictly. See also~\cite[Theorem~11]{jaax} for a more general upper bound.

\emph{(ii)} Give command $b$ weight $d_b=b+(q-1)t\ge0$. For $x_0=0$ and $x_j=qx_{j-1}+b_j$, telescoping $d_{b_j}=(x_j-t)-q(x_{j-1}-t)$ gives
\[
 \sum_{j=1}^{k}d_{b_j}q^{1-j}=qt+q^{1-k}(x_k-t).
\]
The first weight is undiscounted. A word attains $qt$ exactly when it reaches $t$, so a shortest witness can have exponential length. For target $T$ and weights $d$, set $s_0=T$ and $s_j=q(s_{j-1}-d_j)$. Then $s_k=q^k(T-\sum_{j=1}^k d_jq^{1-j})$. Search for zero within $|s|\le\max(T,q\max d)$ as in (i). See also~\cite[extended version, Theorem~25]{tds}.

\emph{(iii)}
We specialize Baader and Rydval~\cite[Lemma~4 and the paragraph following it]{br}. They note an NP lower bound in dimension one. Here $R_{a,b}(x,y)$ means $y=ax+b$ over $\Q$. Let $f$ be a functional feature, $g$ a role and $\mathsf{Hit}$ a concept name. Write $A_c=\exists f,f.R_{0,c}$ for the test $f=c$. Use the inclusions
\[
 \top\sqsubseteq\exists f,gf.R_{q,b}\ \text{ for each }b,\qquad
 A_t\sqsubseteq \mathsf{Hit},\qquad \exists g.\mathsf{Hit}\sqsubseteq \mathsf{Hit} .
\]
The first group of inclusions forces, for each $b$, a $g$-successor with feature value $qx+b$ at every individual of value $x$. If a word reaches $t$, its path in any model forces $\mathsf{Hit}$ back to every individual of value zero. Hence the TBox entails $A_0\sqsubseteq \mathsf{Hit}$.

Conversely, take individuals indexed by $\Q$, with $f(x)=x$, $g$-edges $(x,qx+b)$ for exactly the given maps, and $\mathsf{Hit}$ the points reaching $t$ in zero or more steps. This is a model. From zero every step stays integral, so if the integer instance is negative, zero witnesses failure of subsumption. There are at most $K+2$ inclusions. The binary coefficients are part of the input. This lower bound does not decide general subsumption.
\end{proof}

\section{What if the point of return is unknown?}\label{sec:agreement}
Recall $3x+1$ and $3x-2$ from the introduction. Every nonempty word from zero ends at $1$ modulo three, so zero can never return. Yet the same two maps give
\[
                 0 \xrightarrow{\,3x+1\,} 1 \xrightarrow{\,3x-2\,} 1 .
\]
Repeating the second step keeps the run at $1$. Repeating the first map instead makes it escape. What changes if we let the run choose \emph{which point} to revisit?

Let $\mathcal F$ be a finite nonempty set of maps $f(x)=A_fx+b_f$ on $\Z^d$.
Write $\to^*$ for a finite word and $\to^+$ for a nonempty one. A schedule is an infinite word over $\mathcal F$. Its run is bounded if it visits only finitely many states, equivalently if their norms are bounded. A bounded run repeats a state, and any segment between two visits can be repeated forever. Thus a finite witness suffices even if the original schedule never becomes periodic.
\begin{center}\small
\begin{tabular}{@{}ll@{}}
\toprule
Question & Finite witness\\
\midrule
Does the given $x$ return? & $x\to^+ x$\\
Is some run from $x$ bounded? & $x\to^* y\to^+ y$ for some $y$\\
Does any start admit a bounded run? & $y\to^+ y$ for some $y$\\
\bottomrule
\end{tabular}
\end{center}

The example admits both outcomes from zero. In general, let $U$ consist of starts admitting a bounded run, and $I$ of starts from which every run is bounded. A point in $U\setminus I$ is \emph{sensitive}. \emph{Pointwise agreement} asks whether a given point is outside this set. \emph{Global agreement} asks whether the set is empty. The common outcome may depend on the start.

\begin{theorem}\label{main}
For each fixed $d\ge1$, pointwise and global agreement have the following complexities. Pointwise hardness holds with the start fixed at the origin.
\begin{center}\small
\begin{tabular}{@{}lll@{}}
\toprule
Dimension & Both agreement problems & Restriction for hardness\\
\midrule
$1$ & \ps-complete & Common slope $B$ varying with the input\\
$2$ & $\Pi^0_1$-complete & Diagonal expansions and one fixed reset\\
$d>2$ & $\Pi^0_1$-complete & Two active coordinates suffice\\
\bottomrule
\end{tabular}
\end{center}
For a specified start on the line, hardness persists at every fixed integer slope $q\ge3$ (Theorem~\ref{thm:fixed}).
\end{theorem}
Here $\Pi^0_1$ denotes complements of computably enumerable sets. Reductions are many-one, polynomial-time for \ps\ and computable for $\Pi^0_1$.

\paragraph*{Why the fixed-slope proof stops here}
In the return construction of Theorem~\ref{thm:stop}, $f_-$ fixes $t$ even on a no-instance. Repeating a map with positive translation from $t$ gives escape. Thus $t$ is always sensitive. For the global lower bound we must account for \emph{all} possible return points.

In the reductions below every start admits escape, so $I=\varnothing$. Global agreement then means that no point returns. Indeed, any returning point witnesses disagreement, while every bounded run contains a return. On the line we allow the slope to vary to rule out even cycles that start midway through a computation (Section~\ref{strip}). Global agreement at a fixed $q\ge3$ remains open.

\newpage
\section{Deciding agreement on the line}\label{line}
Call $f(x)=ax+b$ an expansion if $|a|\ge2$. We decide $I$ and $U$ separately.

\paragraph*{Unbounded schedules}
If an expansion exists, $I$ consists precisely of the common fixed points. Repetition of the expansion gives escape off its fixed point. A map moving that point permits escape there too. Without expansions a nonzero translation or two distinct reflections give escape everywhere. If none of these escape mechanisms applies, only constants, the identity and at most one reflection occur. Every orbit is finite.

When $I\ne\varnothing$, both agreement tests are polynomial. Without expansions $I=\Z$. Otherwise all maps fix one integer $p$. If all expand, distances from $p$ at least double, so $U=I$. Any other map gives $U=\Z$ by repetition.

\paragraph*{Bounded schedules}
Any constant, identity or reflection gives a bounded schedule from every point by repetition. Translations of both signs do so too, by repeating a word of total displacement zero. In all these cases the preceding unboundedness test also settles global agreement. In particular, when an expansion exists there is an integer outside its fixed point.

Suppose there is still a translation. By changing coordinates from $x$ to $-x$ if necessary, assume all translations are positive. Choose one of step $p>0$. An unbounded schedule always exists. There are two cases.
\begin{itemize}
\item If a negative expansion $g$ is available, choose $H$ large enough that $g(H)\le H$. From any start translate as needed to reach a value at least $H$, apply $g$ and translate back into $[H,H+p-1]$. Iterating this procedure stays bounded, since after the first return only finitely many values arise, even during the excursions.
\item Otherwise all slopes are positive. A bounded schedule from $x$ exists exactly when some expansion satisfies $g(x)\le x$. If none does, every map increases every integer at least $x$ by at least one. If such a $g$ exists, then $g(y)\le y$ for all $y\le x$. Apply $g$ and translate back into $[x-p+1,x]$, repeating from this finite interval. For global sensitivity, such an $x$ exists exactly when there is an expansion, since a positive expansion decreases sufficiently negative integers.
\end{itemize}

\paragraph*{Only expansions remain}
Put $M=\max_f |b_f|$. When $|x|>M$, every step increases absolute value by at least one. A bounded run exists from $x$ exactly when it can reach a directed cycle inside $[-M,M]$ without leaving the interval. From a specified start inside, guess a path of length at most $2M$ followed by a nonempty return of length at most $2M+1$. Store the current integer, cycle entry and counters in binary. The temporary products also have polynomial bit length. For global sensitivity guess the initial point inside this interval and check that it admits an unbounded schedule too. Nondeterministic polynomial space equals deterministic polynomial space~\cite{savitch}, which also gives the complement tests. This proves both upper bounds on the line.

\section{Ruling out every return point on the line}\label{strip}
We reduce intersection nonemptiness for a list of complete deterministic finite automata (DFAs) on a common alphabet, a \ps-complete problem~\cite{kozen,dfa}. In Section~\ref{sec:radix} we prescribed the initial queue. Here the first row may be arbitrary. We force all later rows to pass the checks and every infinite computation to restart from a prescribed row.

\subsection{Two checks in a single affine update}
Fix a width $L\ge1$. A tile has colors $(l,r,u,v)$ on its left, right, top and bottom, each in $\{0,\ldots,C-1\}$ for $C\ge2$. In a stream of tiles numbered from $1$ require
\begin{equation}\label{matches}
                  l_t=r_{t-1},\qquad u_t=v_{t-L}.
\end{equation}
Use zero for missing history. The horizontal rule also applies between consecutive rows. Choose any integer $B\ge 2C^2+2$ and write $D=B^L$. Each tile supplies just one command
\begin{equation}\label{slope}
           x\longmapsto Bx+D(l+Cu)-B^{L-1}r-Cv .
\end{equation}
All choices are always enabled. A mismatch must be detected by the arithmetic itself.

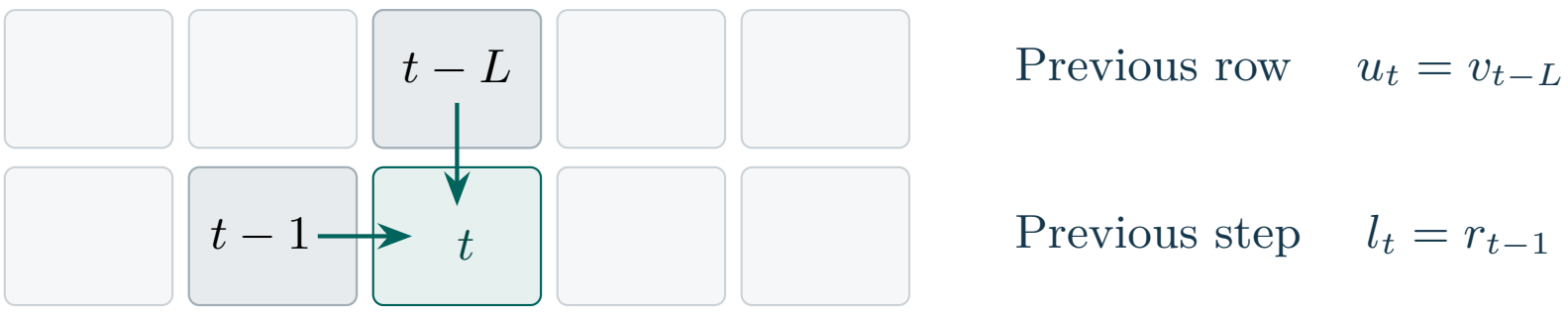
\begin{figure}[ht]
\centering
\begin{tikzpicture}[x=1cm,y=1cm,>=Stealth,font=\small]
\foreach \i in {0,...,4}{
 \foreach \j in {0,1}{
  \filldraw[fill=ink!4,draw=ink!22,rounded corners=2pt] (1.23*\i,1.05*\j) rectangle +(1.12,.92);
 }}
\filldraw[fill=teal!10,draw=teal,rounded corners=2pt] (2.46,0) rectangle +(1.12,.92);
\filldraw[fill=ink!10,draw=ink!40,rounded corners=2pt] (2.46,1.05) rectangle +(1.12,.92);
\filldraw[fill=ink!10,draw=ink!40,rounded corners=2pt] (1.23,0) rectangle +(1.12,.92);
\node at (3.02,1.58) {$t-L$};
\node at (1.71,.46) {$t-1$};
\node[text=teal!70!black] at (3.08,.4) {$t$};
\draw[->,thick,teal] (3.02,1.35) -- (3.02,.66);
\draw[->,thick,teal] (2.09,.46) -- (2.72,.46);
\node[anchor=west,text=ink] at (6.62,1.58) {Previous row \quad $u_t=v_{t-L}$};
\node[anchor=west,text=ink] at (6.62,.46) {Previous step \quad $l_t=r_{t-1}$};
\end{tikzpicture}
\caption{The integer stores the last horizontal color and one row of vertical colors. The width is five in this example.}\label{fig:tiles}
\end{figure}

\begin{lemma}\label{tail}
From zero a schedule is bounded exactly when it satisfies~\eqref{matches} at every step. From any integer, boundedness forces~\eqref{matches} at every $t>L$.
\end{lemma}
\begin{proof}
Put $p_0=0$ and for $t\ge1$ let
\[
 p_t=-B^{L-1}r_t-C\sum_{j=0}^{L-1}B^jv_{t-j},\qquad e_t=x_t-p_t .
\]
The first term and the geometric sum give
$|p_t|/D\le (C-1)/B+C(C-1)/(B-1)<1/2$.
Substitution in~\eqref{slope} cancels all but the oldest vertical color and the last horizontal color, giving
\[
 e_t=B e_{t-1}+D c_t,\qquad
 c_t=l_t-r_{t-1}+C(u_t-v_{t-L}).
\]
Here $|c_t|\le C^2-1$, and reduction modulo $C$ shows that $c_t=0$ exactly when both checks pass. Once $e_t/D$ is integral, it remains integral. If it is also nonzero, its absolute value increases strictly at every subsequent step, since $B-(C^2-1)>1$. This precludes boundedness. From zero, integrality holds from the start and the first mismatch makes the error nonzero. Conversely, if all tests pass, $x_t=p_t$ remains bounded. From an arbitrary integer, $e_L$ is divisible by $D$ since $B^L=D$. Thus a bounded trajectory must satisfy $e_t=0$ for all $t\ge L$.
\end{proof}

\paragraph*{Why an arbitrary integer can hide only a prefix}
Unrolling the error recurrence through the first row gives
\[
                 e_L=D\left(x_0+\sum_{t=1}^{L} B^{L-t}c_t\right).
\]
A nonzero starting value might exactly cancel the first row's errors. After that row the error is an integer multiple of $D$. Either it vanishes forever or its magnitude grows without bound. This is why the reduction needs a stream that forces acceptance even if the first row carries arbitrary data.

\emph{Following one mismatch.} Take $C=2$, $L=2$, $B=10$ and $D=100$. To illustrate the arithmetic independently of the automata, use three tiles, listed in $(l,r,u,v)$ order. The right and bottom colors are always one. Only the first two checks have missing history.
\[
\begin{array}{c@{\quad}c@{\quad}r@{\quad}l}
\text{tile}& (l,r,u,v)& b & \text{required history}\\
\hline
 A &(0,1,0,1)& -12 & \text{neither neighbor present}\\
 B'&(1,1,0,1)& 88 & \text{only the horizontal neighbor present}\\
 C'&(1,1,1,1)& 288 & \text{both neighbors present}
\end{array}
\]
The first two tiles produce $-12$ and then $-32$. At step three, $C'$ matches both neighbors and fixes $-32$. Using $B'$ again passes the horizontal test but fails the vertical one. The next state is $-232$, an error of $-2D$. The factor ten in the update prevents any later correction.

\begin{figure}[ht]
\centering
\begin{tikzpicture}[x=1cm,y=1cm,>=Stealth,font=\small,
   value/.style={draw=ink!50,fill=ink!4,minimum width=1.28cm,minimum height=.7cm,rounded corners=2pt},
   ok/.style={draw=teal,fill=teal!5,text=teal!85!black},
   bad/.style={draw=rust,fill=rust!5,text=rust},
   arrow/.style={->,semithick,ink}]
\node[value] (x) at (0,0) {$0$};
\node[value] (a) at (2.9,0) {$-12$};
\node[value] (b) at (5.9,0) {$-32$};
\node[value,ok] (c) at (9.4,.84) {$-32$};
\node[value,bad] (d) at (9.4,-.84) {$-232$};
\draw[arrow] (x)--node[above] {$A$} node[below] {$b=-12$} (a);
\draw[arrow] (a)--node[above] {$B'$} node[below] {$b=88$} (b);
\draw[arrow,teal] (b.east)--node[above,sloped] {$C'$} (c.west);
\draw[arrow,rust] (b.east)--node[below,sloped] {$B'$} (d.west);
\node[right=.25cm of c,teal!85!black] {$e_3=0$};
\node[right=.25cm of d,rust] {$e_3=-200$};
\end{tikzpicture}
\caption{Three steps of $x\mapsto 10x+b$. Both branches write the same colors, hence both have $p_3=-32$. Only the upper branch checks the right value from two steps ago.}\label{fig:trace}
\end{figure}
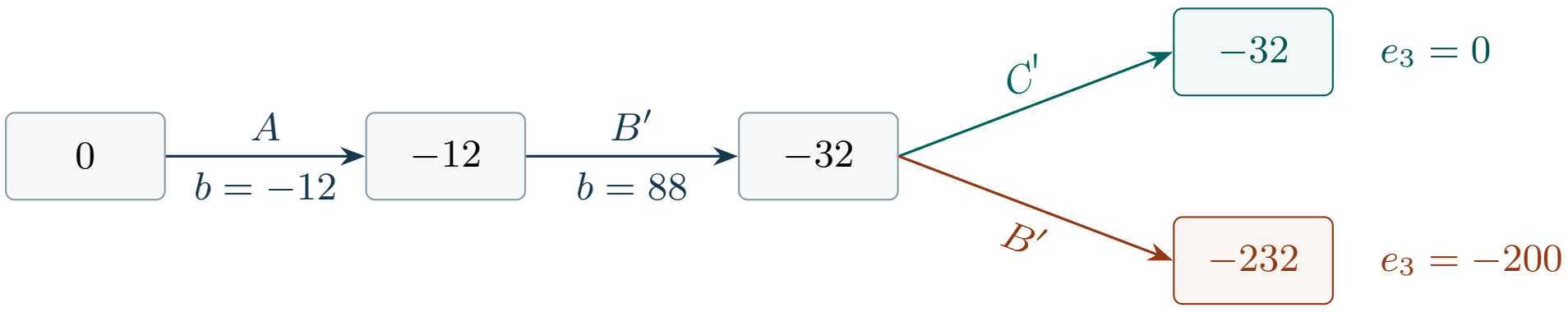

\subsection{An infinite strip tests a common word}
Take $k\ge1$ complete DFAs with state sets $Q_1,\ldots,Q_k$ over the same nonempty alphabet. Choose
\[
                    L=k+\sum_{j=1}^k\lceil\log_2 |Q_j|\rceil,
          \qquad 2^L>\prod_{j=1}^k |Q_j| .
\]
Pad the list to length $L$ with one-state automata accepting all words. A row stores one state per column and one counter bit per column, with the low bit at the left. Its top and bottom colors encode triples (column, state, bit). All colors except the missing-history color are positive. Use a separate horizontal boundary color $\#$.

An infinite stream could start in the middle of a row with arbitrary states and simulate the same rejecting configuration forever. The counter prevents this. Each letter row advances it by one. A restart resets the counter only after all machines accept. The counter has enough room for a shortest accepting computation.

\emph{Three kinds of rows.} In column $j$ let $s_j^0$ be the initial state, $F_j$ the accepting set and $\delta_j$ the transition function. A triple $(j,s,b)$ records state $s$ and bit $b$. Include every tile specified below.
\begin{center}\small
\begin{tabular}{@{}llll@{}}
\toprule
Mode & Top & Bottom & Condition\\
\midrule
Initialize & $0$ & $(j,s_j^0,0)$ & First left color $0$\\
Letter $a$ & $(j,s,b)$ & $(j,\delta_j(s,a),(b+c)\bmod 2)$ & $c'=\lfloor(b+c)/2\rfloor$\\
Restart & $(j,s,b)$ & $(j,s_j^0,0)$ & $s\in F_j$\\
\bottomrule
\end{tabular}
\end{center}
Letter and restart rows start with left color $\#$. Every row ends with right color $\#$. Each internal edge records the next column and the mode, including the letter in a letter row. In that row it also carries the outgoing bit $c'$ as the next incoming bit $c$. Require $c=1$ at the first column and $c'=0$ at the last. Internal tags, vertical triples, $0$ and $\#$ are disjoint.
When $L=1$ the first and last requirements apply to the same tile. All right and bottom colors are positive. Number the colors from $0$ to $C-1$. The width, number of colors and tile count are polynomial in the input length. Choose $B=2C^2+2$ or round this value up to a power of two. In either case $B$ has polynomial \emph{value}, and the translations in~\eqref{slope} have $O(L\log B)$ bits.

\begin{lemma}\label{dfa}
The following are equivalent.
\begin{enumerate}[(i)]
\item The original automata accept a common finite word, possibly empty.
\item A stream of tiles passes both checks in~\eqref{matches} from the beginning.
\item A stream of tiles passes both checks for all sufficiently large times.
\end{enumerate}
\end{lemma}
\begin{proof}
If the intersection is nonempty, a shortest common word has length less than $\prod_j|Q_j|$ by deleting loops in the product automaton. Initialize once. Execute its letter rows followed by a restart and repeat these rows forever. No counter overflows. This proves (i) implies (ii), and (ii) implies (iii) immediately.

Assume (iii). For $t>L$ in the matching tail, $u_t=v_{t-L}>0$ and $l_t=r_{t-1}>0$. Hence no initialization tile can appear, even in the middle of a row. In the matching tail, every internal horizontal step advances the column index. Within $L$ steps we cross a row boundary. From then on every complete row begins at $\#$ and consists entirely of a single letter mode or a restart. If a complete row starts at $s$, then $u_{s+L+j}=v_{s+j}$ for $0\le j<L$, and the horizontal tags force column $j+1$ at offset $j$ in both rows. Each state and counter bit therefore passes to the same column. The $L$-bit counter cannot increase forever without overflow, so restarts occur infinitely often. Between two successive such restarts every state runs from its initial state to acceptance on the same word. This proves (i), including the case of consecutive restarts.
\end{proof}

\begin{proof}[Proof of Theorem~\ref{main} on the line]
The first tile of the initialization row gives $x\mapsto Bx-a$, where $a=B^{L-1}r+Cv$. Its fixed point is $a/(B-1)$. Since $a\equiv r+Cv\pmod{B-1}$ and $0<r+Cv\le C^2-1<B-1$, this point is not an integer. Repeating this one command multiplies the distance to it by $B$ at each step, so $I=\varnothing$ on every instance.

By Lemmas~\ref{tail} and~\ref{dfa}, a common word gives $0\in U$, while an empty intersection gives $U=\varnothing$. Thus agreement at zero and global agreement both decide intersection emptiness. Use closure of \ps\ under complement and the upper bounds of Section~\ref{line}.
\end{proof}

\section{From an unknown start to an integer target}\label{sums}

For maps $x\mapsto Bx+b$, a bounded run from $x$ represents the integer $-x$ as a discounted sum. Ruling out every return point therefore excludes \emph{all} integer targets at once. In Figure~\ref{fig:trace} take the upper branch and repeat $C'$ forever. The translations give
\[
  \frac{-12}{10}+\frac{88}{10^2}+\sum_{t=3}^\infty\frac{288}{10^t}
       =-1.20+0.88+0.32=0.
\]
The lower branch leaves a partial sum of $-232/10^3$. Even the largest possible tail adds only $32/10^3$. The following result uses this relation for arbitrary sequences.

We use the notation $S_B(E)$ of Section~\ref{sec:radix}.
\begin{corollary}[Unconstrained discounted sums]\label{cor:gtds}
For an input integer $B\ge2$ the following problems are \ps-complete, even when $B$ is a power of two supplied in unary.
\begin{enumerate}[(i)]
\item Does $0\in S_B(E)$, with one negative weight and all others strictly positive?
\item Does $S_B(P)$ contain an integer, with all weights in $P$ strictly positive?
\end{enumerate}
For (ii) the reduction supplies a positive integer $a$ such that either $a\in S_B(P)$ or $S_B(P)\cap\Z=\varnothing$. In particular the specified positive target problem is also \ps-complete.
\end{corollary}
\begin{proof}
Reject an empty alphabet. For any integer $x_0$, put $x_t=Bx_{t-1}+b_t$. Then
\[
 B^{-t}x_t=x_0+\sum_{j=1}^t b_jB^{-j}.
\]
Boundedness implies that the full sum equals $-x_0$. Conversely that equality yields $x_t=-\sum_{j\ge1}b_{t+j}B^{-j}$, of magnitude at most $\max_{b\in E}|b|/(B-1)$. For a specified integer target start at its negative. To test existence of any integer target, guess a start in this range. Section~\ref{line} gives both upper bounds even for binary $B$.

Take the strip translations as $E$ and round $2C^2+2$ up to a power of two. This takes polynomial time even in unary. Only the first initialization tile has $l=u=0$, giving $-a$. All other translations are at least $D-B^{L-1}(C-1)-C(C-1)\ge B^{L-1}(B-C^2+1)>0$. Any weight sequence thus lifts to a tile sequence with the same trajectory.

By Lemmas~\ref{tail} and~\ref{dfa} a common word exists exactly when $0\in S_B(E)$. Every zero sum starts with $-a$ since the two initial checks require $l=u=0$. No later tile can use it, as every right color is positive. Put $P=E\setminus\{-a\}$. Deleting the first weight and shifting the exponents down by one, or prepending $-a$ in the other direction, gives
\[
 0\in S_B(E)\quad\Longleftrightarrow\quad
 0\in -a/B+B^{-1}S_B(P)\quad\Longleftrightarrow\quad a\in S_B(P).
\]
With no common word, $U=\varnothing$ excludes \emph{every} integer from $S_B(E)$ and hence from its subset $S_B(P)$. This proves both reductions.
\end{proof}
Removing $-12$ in the example represents $12$ using $88$ once and then $288$ forever. Positivity alone also follows by translation. For any integer $K$,
$S_B(E+(B-1)K)=S_B(E)+K$, so a large enough $K$ makes all weights positive and preserves integer attainability.
\subsection*{Where the complexity changes}

\begin{proposition}[Slope two]\label{two}
For a nonempty finite set of maps $x\mapsto 2x+b$, let $b_-$ and $b_+$ be the smallest and largest translations. Then $U=[-b_+,-b_-]\cap\Z$. If $b_-<b_+$ every point of $U$ is sensitive. Otherwise agreement holds everywhere.
\end{proposition}
\begin{proof}
Below $-b_+$ even the largest translation sends $x$ strictly downwards, and above $-b_-$ even the smallest sends it strictly upwards. Within the interval let $c=-(b_++b_-)/2$. The map $2x+b_+$ sends $[-b_+,c]$ onto $[-b_+,-b_-]$ and $2x+b_-$ does the same for $[c,-b_-]$. Choosing the appropriate map at each step preserves the interval. For $b_-<b_+$ there is no common fixed point, so escape is possible from every integer by Section~\ref{line}. If $b_-=b_+$ there is just one schedule.
\end{proof}

Boundedness alone cannot detect a return. With $2x+1$ and $2x-1$, zero admits a bounded run, yet every step gives an odd integer. Proposition~\ref{binary} detects the obstruction.

\emph{Why the interval argument stops.} At base three the two endpoint choices may leave a gap. Take $E=\{-2,2\}$. The candidate interval is $[-1,1]$. Its endpoints are fixed by one map each, but both choices at zero leave the interval. An interval test using only the extremal weights therefore loses information. Adjoining $0$ to $E$ preserves both extrema and gives a bounded run from zero.

\emph{Why weight encoding matters.} Let $M$ be the largest absolute weight. With unary weights, the graph on $[-M,M]\cap\Z$ has polynomial size. Build its edges $x\mapsto Bx+b$ that stay inside, then prune sinks. The remaining vertices are precisely the negatives of the attainable integers. This decides both problems in polynomial time even for binary $B$. In our reduction $B$ is polynomially bounded but the factor $B^L$ permits exponentially large weights.

\paragraph*{What changes when the order is free?}
Boker, Henzinger and Otop~\cite[extended version, Theorems~15 and~24]{tds} give \ps\ upper bounds at reciprocal integer discounts for two weights (TDS) and an input alphabet (GTDS), even with an $\omega$-regular constraint. Their sums start at index zero, so multiply our targets by $B$. Existence of an integer is invariant since $B S_B(P)=\bigcup_{b\in P}(b+S_B(P))$.

Corollary~\ref{cor:gtds} gives matching hardness for GTDS with every sequence allowed. Our bound on the alphabet size does not settle hardness for two weights. Bertrand et al.~\cite{stochastic} ask about probability. Even an attainable sum can have probability zero, as for the target zero under independent fair choices of $0$ and $1$.

\section{Why a second coordinate changes the answer}\label{plane}
On the line we searched a finite interval for a return. In the plane we can store two growing words and test equality with a single reset. A successful test allows a return to the point just after the reset. Once a nonzero discrepancy reaches the reset, no later reset can erase it.
In the Post correspondence problem~\cite{post}, the input is a nonempty list of pairs $(s_i,t_i)$ of nonempty words over $\{1,2\}$. A solution is a nonempty list of indices, with repetitions allowed, for which the concatenations coincide. This version of \pcp\ is complete for computably enumerable sets. Enumeration gives membership. Appendix~\ref{app:pcp} recalls the hardness argument, including the nonemptiness convention.

\emph{One extra digit.} Write $\ell(s)$ for the string obtained by inserting $3$ before each digit of $s$, and $\eta(s)$ for the string obtained by inserting $3$ after each digit. For each input pair supply two ordinary tiles
\[
           (\ell(s_i),\eta(t_i)) \qquad\text{and}\qquad (\ell(s_i)3,\eta(t_i)).
\]
A block of tiles spells strings $u,v$ on its two sides. We allow the empty block. Call a block successful when $u=3v$, where $3v$ denotes concatenation with an initial digit.

\begin{lemma}\label{encoding}
A successful block exists exactly when the input has a solution.
\end{lemma}
\begin{proof}
An empty block fails. Erasing all $3$'s in a successful block gives a nonempty solution. Conversely, take a solution with common word $s$ and use the second tile variant only at its last position. Then $\ell(s)3=3\eta(s)$.
\end{proof}

\emph{Example.} The pairs $(1,12),(21,1)$ match in that order. In the following display the initial digit in the lower row is supplied by the reset. The extra digit at the end of the upper row comes from the second variant of the last tile.
\[
\begin{array}{r@{\qquad}ccc@{\qquad}l}
  &\text{initial}&\text{first tile}&\text{last tile}&\text{result}\\
 \text{left}&\epsilon&31&32313&3132313\\
 \text{right}&3&1323&13&3132313
\end{array}
\]

\paragraph*{Ordinary maps and the reset}
Use base five. A tile $(u,v)$ gives an ordinary command
\begin{equation}\label{ordinary}
        (x,y)\longmapsto (ax+b,py+f),\qquad
        (a,b,p,f)=(5^{|u|},\val(u),5^{|v|},\val(v)).
\end{equation}
The empty string has value zero. Composition concatenates words, so the same formula holds for an entire block, including the identity for the empty block. All nonempty digit strings here have positive value and omit the largest base-five digit. Thus for an individual tile $1\le b\le a-2$ and $1\le f\le p-2$. For every integer $x$,
\[
                      |ax+b|\ge |x|+1 .
\]
For $x\ge0$ use $b\ge1$. For $x\le-1$ use $(a-1)|x|-b\ge1$. Every ordinary tail escapes, even from negative coordinates.

Add exactly one further command, independent of the instance,
\begin{equation}\label{reset}
         R(x,y)=(4\delta,\,3-4\delta),\qquad \delta=x-y .
\end{equation}
Its linear part has rank one. The reset maps the diagonal to $(0,3)$ and records any discrepancy off the diagonal.

\begin{lemma}\label{growth}
Let $\delta$ be the discrepancy immediately before a reset. After the reset and any block of ordinary commands, including an empty block, the new discrepancy satisfies
\begin{equation}\label{cycle}
                  \delta'=4(a+p)\delta+b-(3p+f).
\end{equation}
If $\delta\ne0$ then $|\delta'|\ge |\delta|+1$. If $\delta=0$ then $\delta'=0$ exactly for a successful block.
\end{lemma}
\begin{proof}
The two updated coordinates are $4a\delta+b$ and $3p-4p\delta+f$. The integer $3p+f$ encodes the word $3v$. Since there are no leading zeros, equality with $b$ is precisely $u=3v$. In all cases $|b-(3p+f)|\le\max(a-1,4p-1)\le4(a+p)-2$. Subtract this bound from $4(a+p)|\delta|$ for $|\delta|\ge1$.
\end{proof}

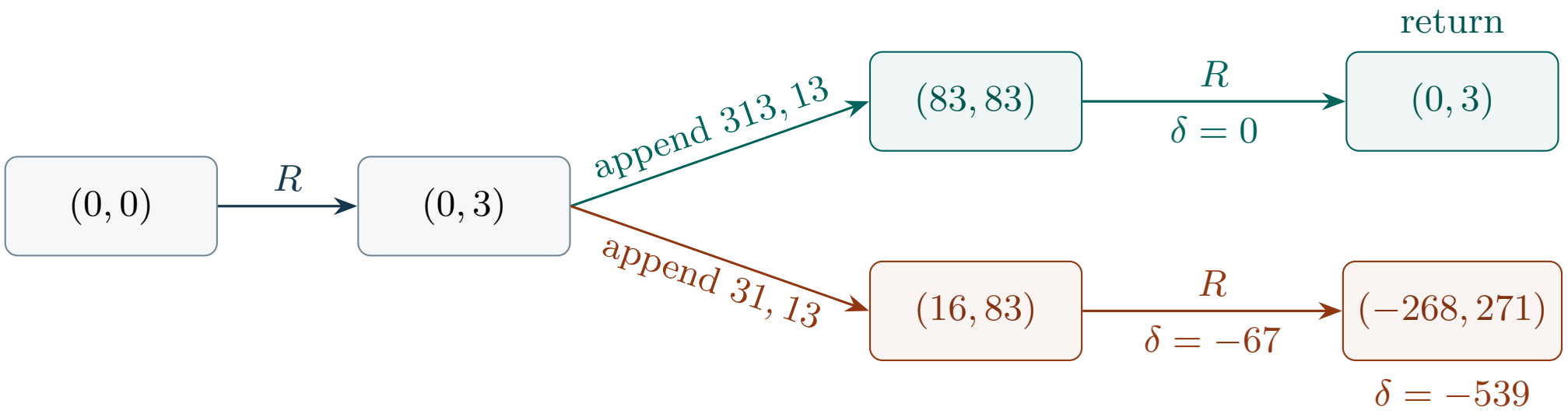
\begin{figure}[ht]
\centering
\begin{tikzpicture}[x=1cm,y=1cm,>=Stealth,font=\small,
 box/.style={draw=ink!60,fill=ink!4,rounded corners=3pt,minimum width=1.8cm,minimum height=.84cm},
 pass/.style={draw=teal,fill=teal!6,text=teal!85!black},
 fail/.style={draw=rust,fill=rust!5,text=rust!90!black},
 edge/.style={->,semithick,ink},tag/.style={fill=white,inner sep=2pt,font=\small}]
\node[box] (o) at (0,0) {$(0,0)$};
\node[box] (s) at (3,0) {$(0,3)$};
\node[box,pass] (m) at (7.35,.89) {$(83,83)$};
\node[box,fail] (u) at (7.35,-.89) {$(16,83)$};
\node[box,pass] (y) at (11.4,.89) {$(0,3)$};
\node[box,fail] (n) at (11.4,-.89) {$(-268,271)$};
\draw[edge] (o)--node[above] {$R$} (s);
\draw[edge,teal] (s.east)--node[tag,sloped,above] {append $313,13$} (m.west);
\draw[edge,rust] (s.east)--node[tag,sloped,below] {append $31,13$} (u.west);
\draw[edge,teal] (m)--node[above] {$R$} node[below] {$\delta=0$} (y);
\draw[edge,rust] (u)--node[above] {$R$} node[below] {$\delta=-67$} (n);
\node[above=1pt of y,text=teal!85!black] {return};
\node[below=1pt of n,text=rust] {$\delta=-539$};
\end{tikzpicture}
\caption{The two variants of the input pair $(1,1)$. Digits on the arrows are in base five. States are in decimal. The upper path returns to the post-reset point. In the lower path even an immediate second test cannot erase the discrepancy.}\label{fig:reset}
\end{figure}

\begin{proof}[Proof of the planar lower bound in Theorem~\ref{main}]
If the input has a solution, take a successful block $w$. From the origin repeat the reset followed by $w$. Each block ends on the diagonal and each reset restores $(0,3)$, so the trajectory is bounded. An ordinary command repeated forever escapes from that same point.

If the input has no solution, consider any initial integer pair. Finitely many resets leave an escaping ordinary tail. For infinitely many resets sample the discrepancy immediately before each one. Even a zero discrepancy becomes nonzero by the next sample. Thereafter its absolute value increases strictly at every sample by Lemma~\ref{growth}. This also covers consecutive resets. Every run is unbounded from every point.

Thus the complement of \pcp\ reduces simultaneously to agreement at the origin and global agreement. Adding coordinates preserved by all commands proves both hardness results in each larger fixed dimension.
\end{proof}

Jungers~\cite{jungers} studies bounded trajectories via mortality, Quartz et al.~\cite{mortality} study $2\times2$ mortality, and Tang and Zhang~\cite{companion} study the query cost of boundedness agreement for hidden nonnegative matrices. Here the maps are explicit.

\emph{Homogenization.} Lifting to $(x,y,z)$ preserves the reduction on $z=1$, giving pointwise hardness for $3\times3$ integer matrices at $(0,0,1)$. Global hardness does not follow. On $z=0$ the lifted reset sends $(1,1,0)$ to zero, while the $j$th power of an ordinary lift sends it to $(a^j,p^j,0)$. Thus every lifted instance has a sensitive point.

Appendix~\ref{app:uniform} gives a stronger statement in dimension three, where a single periodic schedule can work simultaneously from every start.

\subsection{The computability upper bound}
\begin{lemma}\label{enum}
For integer affine maps in any finite dimension, sensitivity at a given point and existence of a sensitive point are computably enumerable.
\end{lemma}
\begin{proof}
By Section~\ref{sec:agreement}, enumerating finite words from $x$ until a state repeats recognizes $x\in U$.

If the finite-word orbit $O(x)$ is infinite, take all shortest words to its points. Any shorter route to a prefix endpoint would shorten the whole word. These words therefore form an infinite finitely branching tree. By K\"onig's lemma it has an infinite branch. No state repeats along the branch. This branch is unbounded. Thus $x\in I$ exactly when $O(x)$ is finite.

Lift $x$ to $(x,1)$ and each map to its homogeneous matrix. Starting with this vector, apply each generator to each new basis vector, retaining independent images. The resulting $r\le d+1$ vectors are reachable and span the orbit by invariance. The restrictions in this basis are rational matrices. If $O(x)$ is finite, at most $|O(x)|^r$ restricted products are distinct, as their values on the basis determine them. Conversely a finite restricted monoid gives a finite orbit.

For rational $r\times r$ matrices the subgroup orders in a finite monoid are bounded in terms of $r$ alone. Thus the bound of Mandel and Simon~\cite{mandel} on the size of a finite monoid with $m$ generators reduces to a computable $f(r,m)$~\cite[Section~1.2]{finite}. Enumerate products until closure or overflow of that bound. This decides $x\notin I$. Search in parallel for $x\in U$ and dovetail over $x$ for the second claim.
\end{proof}
Taking complements gives the $\Pi^0_1$ upper bounds and completes Theorem~\ref{main}.

\section{Finite checks and limitations}\label{sec:checks}
The tests use exact arithmetic. In 9,536 instances, shifting to nonnegative runs preserved the shortest hitting and return times, including nonexistence. Appendix~\ref{app:checks} gives details. The DFA tests exhaust all transition tables and accepting sets with start state zero, at $B=2C^2+2$ and at the next power of two. Each ordinary tile has two words of length one or two over $\{1,2\}$ and a choice of separator variant.
\begin{center}
\begin{tabular}{@{}lrr@{}}
\toprule
Test family & Cases & Positive cases\\
\midrule
Ordered pairs of unary two-state DFAs & 256 & 94\\
Ordered pairs of binary two-state DFAs & 4,096 & 1,858\\
Empty ordinary block & 1 & 0\\
One ordinary tile & 72 & 6\\
Two ordinary tiles, ordered & 5,184 & 52\\
\bottomrule
\end{tabular}
\end{center}
For each base choice the $1{,}952$ accepting pairs gave exact eventually periodic representations of $a$ with positive weights. For each of the other $2{,}400$ pairs the positive-weight graph on encoded states had no infinite walk. A successful block spells $u=3v$. Eight initial points per block gave $42{,}056$ tests in each of dimensions two and three.

\emph{Discounted sums.} For $B=2,\ldots,6$ we tested every subset of $\{-4,\ldots,4\}$ at each of the nine starts in that range. We pruned dead ends in the affine graph and independently refined intervals with exact rational endpoints. 
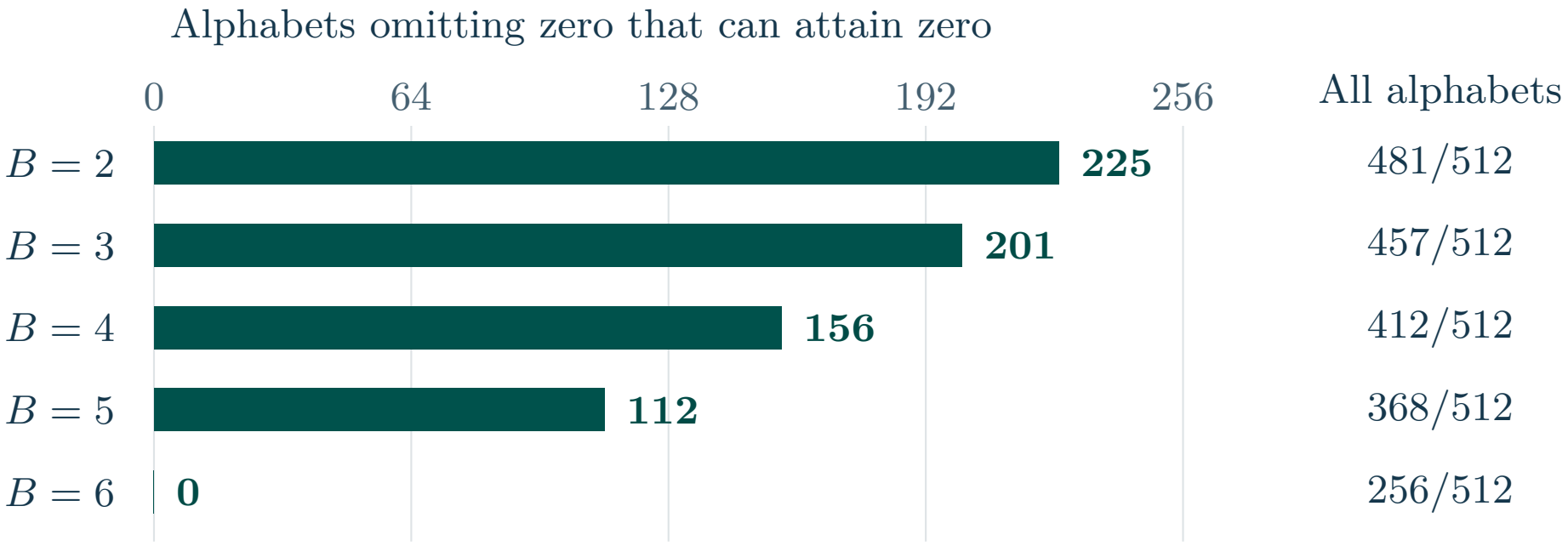
\begin{figure}[ht]
\centering
\begin{tikzpicture}[x=1cm,y=.64cm,font=\small]
\foreach \x/\tick in {0/0,2/64,4/128,6/192,8/256}{
  \draw[ink!14] (\x,.4)--(\x,5.45);
  \node[above,ink!80] at (\x,5.45) {\tick};
}
\foreach \y/\base/\n/\total in {5/2/225/481,4/3/201/457,3/4/156/412,2/5/112/368,1/6/0/256}{
  \node[left,ink] at (-.18,\y) {$B=\base$};
  \fill[teal!82!black] (0,\y-.26) rectangle ({\n/32},\y+.26);
  \node[anchor=west,teal!75!black] at ({\n/32+.05},\y) {\bfseries\n};
  \node[ink] at (10,\y) {$\total/512$};
}
\node[ink] at (10,5.85) {All alphabets};
\node[ink,anchor=west] at (0,6.65) {Alphabets omitting zero that can attain zero};
\end{tikzpicture}
\caption{Each bar counts successes among 256 alphabets omitting zero. The other 256 alphabets always succeed by repeating zero. The last column includes both groups.}\label{fig:discount}
\end{figure}

The two methods returned identical sets for all $2{,}560$ base--alphabet pairs, covering $2{,}560\times9=23{,}040$ start decisions. Zero was attainable in $1{,}974$ cases, including $694$ without a zero weight. At base six a nonzero first digit has magnitude at least one, while the remaining digits can offset at most $4/5$ after scaling by six.

These finite checks do not establish the asymptotic bounds.

\paragraph*{What remains open}
With $3x+b$, deciding whether zero returns is \ps-complete. How hard is it to decide whether \emph{some} integer returns? With two or more distinct translations, every start admits escape. Global agreement then asks exactly the complementary question. The construction of Section~\ref{strip} answers it only when the slope may vary.

\section*{AI methodology}
Generative AI tools developed the proofs and tests, searched the literature, and drafted and reviewed the paper. The authors take responsibility for the results.

\clearpage
\bibliography{references}
\clearpage
\appendix
\section{Why both sides of every tile can be nonempty}\label{app:pcp}
Recall the computation-history proof of \pcp\ hardness. Reachability $C\Rightarrow^* g$ under finitely many string replacements with nonempty sides encodes machine halting. Write the state just before the scanned symbol, bracket the tape, and use local rules for each move. Writing $b$ and moving right uses $qac\to bpc$ for a tape letter $c$ and $qa]\to bp\Box]$ at the end, with $p$ the new state and $\Box$ blank. A left move uses $cqa\to pcb$ and $[qa\to[p\Box b$ at the left end. Only the halting state $q_h$ can introduce a fresh symbol $g$. Add $q_h\to g$ and $cg\to g$, $gc\to g$ for each tape symbol or bracket $c$. All sides are nonempty, and the initial configuration $C$ differs from $g$.

Use fresh markers $\#,\vdash,\dashv,*$. Let $\lambda$ insert $*$ before each letter and $\rho$ insert it after each letter. Take the pairs
\[
 (\vdash\lambda(\#),\,\vdash *\rho(\#C\#)),\qquad
 (\lambda(u),\rho(v)),\qquad
 (\lambda(g\#)*\dashv,\,\dashv).
\]
Use a middle pair for each rewrite rule $u\to v$ and each single-letter copy $u=v$ from the rewriting alphabet or $\#$. No rule contains $\#$, and $\vdash,\dashv,*$ are never copied. Each side is nonempty. Only the start pair begins with the same symbol on both sides, so every match begins with it. Its top word has odd length and its bottom word even length. Middle pairs add even lengths on both sides. A second start before any end would place the second $\vdash$ at different positions in the two strings. Only the start pair contains this symbol and contributes it once to each side, so the two occurrences must align. This rules out a second start before the first end. The parity difference forces an end pair to occur.

Only the end pair contains $\dashv$, at the end of both of its words. The first occurrences must align, so truncating a match at its first end pair gives another match. If $U',V'$ are the concatenated middle words before inserting stars, equality up to that end reads
\[
              \lambda(\#U'g\#)*=*\rho(\#C\#V').
\]
Since $\lambda(w)*=*\rho(w)$, this is equivalent to $\#U'g\#=\#C\#V'$. If the middle is empty this forces $C=g$. Otherwise $V'$ ends in $\#$, which can only be copied. The middle thus splits at copied separators into pairs of blocks $(A_j\#,B_j\#)$ for $1\le j\le h$. Comparing the two strings gives
\[
          A_1=C,\qquad B_j=A_{j+1}\quad(1\le j<h),\qquad B_h=g.
\]
Within each block the replacements act on disjoint factors and can be performed in order. Hence $C\Rightarrow^* g$. Conversely encode each step of a derivation as one such block, copying the unchanged letters and the separator. Enclose the blocks in the start and end pairs to get a match.

Finally encode every symbol by a distinct binary word of the same positive length. This preserves equality in both directions and keeps every tile side nonempty.

\newpage
\section{A common schedule for all initial points}\label{app:uniform}
\begin{theorem}\label{uniform}
In dimension three it is undecidable, even under the promise of one of the following alternatives, which alternative holds.
\begin{enumerate}
\item Every trajectory from every point is unbounded.
\item One periodic schedule gives a bounded trajectory from each point, and another periodic schedule gives an unbounded trajectory from each point.
\end{enumerate}
The bound in the second alternative may depend on the point.
\end{theorem}
\begin{proof}
Use the same tiles and write $z=3c+1$ at an integer state $(x,y,c)$. In particular $z$ cannot vanish. Use ordinary commands and a reset given by
\[
 (x,y,c)\mapsto \bigl(4(ax+bz),4(py+fz),4c+1\bigr),
 \qquad R(x,y,c)=(0,3(3\delta+1),\delta),\quad \delta=x-y .
\]
Repeating any ordinary command gives a common escaping schedule since each multiplies $z$ by four. Immediately after a reset write $z=z_0$. After $j$ ordinary commands,
\[
 z_j=4^jz_0,\qquad (x_j,y_j)=4^jz_0(b_j,3p_j+f_j),
\]
where $b_j,p_j,f_j$ encode the prefix. Initially $(b_0,p_0,f_0)=(0,1,0)$. Appending $(a,b,p,f)$ replaces this triple by $(ab_j+b,pp_j,pf_j+f)$, proving the formula by induction. A block of length $h$ followed by a reset gives
\[
 z'=1+3\cdot4^h\bigl(b_h-(3p_h+f_h)\bigr)z_0.
\]
Failure gives $|z'|\ge3|z_0|-1\ge2|z_0|$. Success restores $(0,3,0)$. Repeating the reset followed by a successful block works from every point. Without a solution, infinitely many resets force divergence along the reset times, and any ordinary tail escapes.
\end{proof}

\section{Reproducing the finite checks}\label{app:checks}
Run the twelve scripts in \texttt{anc/} with Python 3.9 or later. The three \texttt{paperII\_} scripts cover the strip, reset and sums in Section~\ref{sec:checks}. The fixed-radix tests use $q\in\{3,4,5,10\}$.

\begin{center}\small
\begin{tabular}{@{}ll@{}}
\toprule
Script without \texttt{.py} & Exact checks\\
\midrule
\texttt{slope\_two} & All 131,071 nonempty subsets of $[-8,8]\cap\Z$ by breadth-first search\\
\texttt{nonnegative} & $1\le t\le 8$, weight $-(q-1)t$ and 1--3 distinct weights from $[1,12]$\\
\texttt{delay\_counter} & All 1,020 binary tapes of lengths 2--9, excluding the DFA decider\\
\texttt{fixed\_radix} & 5,120 strip and DFA cases per $q$, 2,515 positive\\
\texttt{unique} & 30 parity inputs per $q$, 15 unique tails of least period $mL$\\
\texttt{terminal} & Same split, first hit at $(n+1)Lm+1$ without delay\\
\texttt{zero\_return} & 60 unique first returns in 120 cases, at $((n+1)L+1)m$\\
\texttt{independent\_test} & 52 returns in 512 cases, none in 52 stop controls\\
\texttt{width2\_residual} & Full residual graph, 56 positive and 32 negative cases per base\\
\bottomrule
\end{tabular}
\end{center}
At slope two, 130,325 sets allow return. All 64,789 positive cases omitting zero admit a returning pair. The delay test checks 1,044,480 transitions against arithmetic carry lengths. Sweep and rejection each have 8,192 checks. The parity tests use $n=1,\ldots,4$, $m=44$ and $L=n+2$. The restart lengths are 308, 572, 924 and 1,364.

\emph{Interval refinement.} For nonempty $E$ start with $[\min E,\max E]/(B-1)$ and replace each interval $J$ by all $(b+J)/B$. With $R=\lfloor\max_{b\in E}|b|/(B-1)\rfloor$, a hit after $2R+1$ steps suffices. The $2R+2$ integer residuals lie in $[-R,R]$, so two coincide and a block of digits can repeat. Every actual sum survives all refinements.
\end{document}